\documentclass[iicol,pdflatex,sn-basic,Numbered]{sn-jnl}

\usepackage{graphicx}%
\usepackage{multirow}%
\usepackage{amsmath,amssymb,amsfonts}%
\usepackage{amsthm}%
\usepackage{mathrsfs}%
\usepackage[title]{appendix}%
\usepackage{xcolor}%
\usepackage{textcomp}%
\usepackage{flushend}%
\usepackage{manyfoot}%
\usepackage{booktabs}%
\usepackage{algorithm}%
\usepackage{algorithmicx}%
\usepackage{algpseudocode}%
\usepackage{listings}%
\usepackage{array}%

\let\orcidlogo\relax
\usepackage{orcidlink}

\theoremstyle{thmstyleone}%

\theoremstyle{thmstyletwo}%

\theoremstyle{thmstylethree}%

\usepackage{tabularx}%
\usepackage{etoolbox}%
\usepackage{microtype}%
\hypersetup{pdftitle={DocLayout-MM-RAG Bench: A Provenance-Linked Benchmark for Document-Structure Representation, Supporting-Evidence Retrieval, and Answer Generation},pdfauthor={Andrew Brown, Christopher Baker, Karen Rafferty, Barry Devereux}}

\newcommand{\pubtable}[1]{\centering\tablebodyfont\setlength{\tabcolsep}{#1}\renewcommand{\arraystretch}{1.1}}
\AtBeginEnvironment{table}{\setlength{\topsep}{0pt}\setlength{\partopsep}{0pt}}
\makeatletter

\mathchardef\UrlBreakPenalty=5000 \mathchardef\UrlBigBreakPenalty=100
\makeatother

\begin{document}

\title[DocLayout-MM-RAG Bench]{
DocLayout-MM-RAG Bench: A Provenance-Linked Benchmark for Document-Structure Representation, Supporting-Evidence Retrieval, and Answer Generation}

\author*[1]{\fnm{Andrew} \sur{Brown}\,
\orcidlink{0009-0004-9250-9038}}
\email{abrown82@qub.ac.uk}

\author[1]{\fnm{Christopher} \sur{Baker}\,
\orcidlink{0000-0002-0231-5087}}

\author[1]{\fnm{Karen} \sur{Rafferty}\,
\orcidlink{0009-0005-6889-8587}}

\author[1]{\fnm{Barry} \sur{Devereux}\,
\orcidlink{0000-0003-2128-8632}}

\affil*[1]{\orgname{Queen's University Belfast}, \orgaddress{\city{Belfast}, \postcode{BT7 1NN}, \country{United Kingdom}}}

\abstract{\textbf{Purpose:} We present \textsc{DocLayout-MM-RAG Bench}, a provenance-linked benchmark for evaluating retrieval-augmented generation (RAG) over visually structured documents across document-structure representation, supporting-evidence retrieval, and answer generation. \textbf{Methods:} The benchmark contains 80 reports and 1{,}559 evidence-linked question--answer instances. Six layout systems are evaluated against a human-refined reference representation, retrieval is assessed across lexical, dense, structure-aware, multimodal, and page-image approaches, and selected retrieval outputs are evaluated under controlled generation conditions alongside no-evidence and reference-support settings. \textbf{Results:} Page-macro BBox-F1@0.50 reaches 86.0\% on Annual Reports and 89.3\% on Professional Services Reports, whereas element-type classification and structural-depth recovery show greater variation across conditions. Supporting-evidence retrieval varies with retrieval-unit construction and contextual extent. LLM-as-a-judge accuracy increases from 22.19\% without document evidence to 74.86--87.24\% with retrieved evidence and 92.82\% under the reference-support oracle. \textbf{Conclusion:} Persistent element-level provenance provides a common element-level evidential reference for diagnosing representation, retrieval, and generation failures in document RAG while allowing systems to use different internal representations and retrieval units.
}

\keywords{
Retrieval-Augmented Generation (RAG);
Document Question Answering;
Document Structure Analysis;
Document Layout Analysis;
Multimodal Document Understanding;
Evidence Retrieval}

\maketitle

\begin{table*}[!t]
\caption{Comparison of benchmarks most closely related to the evaluation dimensions of \textsc{DocLayout-MM-RAG Bench}. Structure evaluation comprises element localisation (Loc.), element classification (Class.), reading-order recovery (Order), and structural-depth recovery (Hier.). The evidence-target column reports the principal form of question-conditioned evidence or retrieval supervision used by each benchmark.}\label{tab:related-work-comparison}
\pubtable{3pt}
\begin{tabularx}{\textwidth}{@{}l*{4}{>{\hsize=.77\hsize\centering\arraybackslash}X}l*{2}{>{\hsize=1.46\hsize\centering\arraybackslash}X}@{}}
\toprule
& \multicolumn{4}{c}{\textbf{Structure evaluation}}
& \multicolumn{3}{c}{\textbf{Question-conditioned evidence and RAG}} \\
\cmidrule(lr){2-5}
\cmidrule(lr){6-8}
\textbf{Benchmark}
& \textbf{Loc.}
& \textbf{Class.}
& \textbf{Order}
& \textbf{Hier.}
& \textbf{Evidence target}
& \textbf{Retrieval}
& \textbf{Generation} \\
\midrule
Comp-HRDoc \cite{wang2024comphrdoc}
& $\checkmark$ & $\checkmark$ & $\checkmark$ & $\checkmark$
& -- & -- & -- \\
MPDocBench-Parse \cite{zhou2026mpdocbenchparse}
& $\checkmark$ & $\checkmark$ & $\checkmark$ & $\checkmark$
& -- & -- & -- \\
OHRBench \cite{zhang2025ohrbench}
& $\circ$ & $\circ$ & $\circ$ & --
& OCR-derived content
& $\checkmark$ & $\checkmark$ \\
MMDocIR \cite{dong2025mmdocir}
& $\circ$ & $\circ$ & -- & --
& Pages / layout elements
& $\checkmark$ & -- \\
MMDocRAG \cite{dong2025mmdocrag}
& -- & -- & -- & --
& Cross-modal evidence
& $\checkmark$ & $\checkmark$ \\
ViDoRe V3 \cite{loison2026vidorev3}
& -- & -- & -- & --
& Pages / evidence regions
& $\checkmark$ & $\checkmark$ \\
\midrule
\textbf{\textsc{DocLayout-MM-RAG Bench}}
& $\checkmark$ & $\checkmark$ & $\checkmark$ & $\checkmark$
& Reference elements
& $\checkmark$ & $\checkmark$ \\
\bottomrule
\end{tabularx}
\par\vspace{4pt}
\parbox{\textwidth}{\raggedright\emph{Symbols:} $\checkmark$ = independently evaluated; $\circ$ = represented or used but not independently evaluated; -- = not benchmarked.}
\end{table*}

\section{Introduction}
\label{sec:introduction}

Retrieval-augmented generation (RAG) grounds answer generation in relevant evidence retrieved from source documents \cite{Lewis2020RAG,RN1881}. However, for visually structured documents, question-relevant evidence may be distributed in prose, tables, figures, captions, pages, and document structure. Evaluating such systems therefore requires more than final-answer quality: it also requires determining whether relevant evidence is preserved in the document representation, successfully retrieved, and supplied to the generator as context.

Existing benchmarks increasingly evaluate document parsing, evidence localisation, multimodal retrieval, document question answering, and attribution. However, these capabilities are often assessed using different representations, supervision granularities, and reference targets. As a result, structural, retrieval, and answer-generation scores need not refer to the same question-conditioned evidential units, limiting analysis of where relevant evidence is preserved, recovered, lost, or successfully used.

We address this problem with \textsc{DocLayout-MM-RAG Bench}, a provenance-linked benchmark for the diagnostic evaluation of document-structure representation, supporting-evidence retrieval, and answer generation over visually structured documents. The benchmark builds on the previously published \textsc{DocLayout-MM-RAG} framework and initial resource \cite{RN1929}; its human-refined layout representation and persistent provenance scheme are retained as foundations of the present benchmark and are not presented as new contributions. The benchmark comprises 80 documents and 1{,}559 evidence-linked question--answer instances from two curated source families: 50 Annual Reports and 30 Professional Services Reports. Persistent element identifiers provide a common element-level evidential reference while allowing evaluated systems to use alternative internal representations and retrieval units.

The benchmark is organised around three research questions:

\begin{enumerate}

\item \textbf{Document-structure representation.}
How closely do document-structure representations produced by evaluated systems agree with the benchmark's reference representation, and to what extent do they preserve question-relevant support elements?

\item \textbf{Supporting-evidence retrieval.}
How do retrieval-unit construction, evidence representation, and ranking strategy affect recovery of question-specific supporting evidence under collection-level retrieval?

\item \textbf{Answer generation.}
Under controlled evidence conditions, how does LLM-as-a-judge accuracy vary with the supporting evidence supplied to the generator?

\end{enumerate}

The paper makes three principal contributions: an expanded benchmark resource whose inherited and newly added annotations undergo a common two-stage review procedure; a provenance-aware evaluation protocol spanning document-structure representation, supporting-evidence retrieval, and answer generation without prescribing a single internal segmentation; and baseline experiments that characterise distinct failure modes across these evaluation tracks.

\section{Related Work}
\label{sec:related-work}

\textsc{DocLayout-MM-RAG Bench} relates to three intersecting strands of work: document-structure representation, question-specific evidence supervision, and multimodal retrieval and generation. Table~\ref{tab:related-work-comparison} compares the benchmarks that most directly overlap with these evaluation dimensions; the discussion below situates the broader literature.

\paragraph{Document-Structure Representation} Document-layout benchmarks evaluate spatial localisation and element classification over visually complex pages \cite{Zhong2019PubLayNet,Li2020DocBank,pfitzmann2022doclaynet,ouyang2025omnidocbench}. Comp-HRDoc extends structure evaluation to page-object detection, reading-order prediction, and hierarchical reconstruction \cite{wang2024comphrdoc}, while MPDocBench-Parse evaluates multi-page parsing together with reading-order and heading-hierarchy recovery \cite{zhou2026mpdocbenchparse}. OHRBench instead examines how OCR-derived representation errors affect downstream retrieval and question answering \cite{zhang2025ohrbench}. This connects representation quality to RAG performance, but does not independently benchmark all four document-structure representation dimensions evaluated here.

\paragraph{Question-Specific Evidence and Document QA} \looseness=-1 Document-QA benchmarks provide question-specific evidence supervision at multiple granularities, including supporting evidence, relevant pages, spatial regions, and multimodal cross-page support \cite{dasigi2021qasper,vanlandeghem2023dude,ma2024mmlongbenchdoc,Tito2023MPDocVQA}. More recent resources provide finer spatial and structured annotations through bounding boxes, evidence entities, and multi-element support \cite{ma2026citevqa,yu2026sciegqa,xiang2026bridge}. DocScope, for example, separately evaluates evidence-page localisation, spatial evidence localisation, factual support, and final-answer verification \cite{feng2026docscope}. These benchmarks establish evidence identification and answer correctness as separable evaluation targets, although their evidence annotations do not generally provide a simultaneous reference for independently evaluating document-structure representation quality.

\paragraph{Multimodal Retrieval, Generation and Attribution} Multimodal document retrieval has been evaluated at several granularities, including pages, semantic entities, and layout elements \cite{ding2024mmvqa,wasserman2025realmmrag,dong2025mmdocir}. MMDocIR explicitly evaluates both page- and layout-element-level retrieval, including paragraphs, equations, tables, figures, and charts \cite{dong2025mmdocir}. Recent work increasingly combines multimodal retrieval with downstream question answering and generation \cite{cho2024m3docrag,pramanick2024spiqa,peng2025unidoc,suri2025visdom}. MMDocRAG provides expert-annotated multi-page and cross-modal evidence supporting retrieval and generation \cite{dong2025mmdocrag}; ViDoRe V3 combines retrieval relevance, spatial evidence localisation, and reference answers \cite{loison2026vidorev3}; and FinRAGBench-V evaluates multimodal RAG with visual citation in financial documents \cite{zhao2025finragbenchv}. More broadly, source attribution and visual citation are established RAG evaluation targets \cite{gao2023alce,sorodoc2025garage,hu2025mcitebench,song2026mavis,ma2026citevqa,zhao2025finragbenchv}.

\paragraph{Positioning of \textsc{DocLayout-MM-RAG Bench}}

Prior work provides task-specific evaluation protocols for document structure, question-specific evidence, multimodal retrieval, generation, and attribution, but commonly supervises these targets at different granularities or against different reference objects. \textsc{DocLayout-MM-RAG Bench} complements these resources by using persistent question-conditioned reference elements as a common element-level evidential reference for cross-track diagnostic comparison, without requiring evaluated systems to adopt the benchmark's internal segmentation.

\section{\textsc{DocLayout-MM-RAG Bench}}

This section describes the benchmark provenance, source-document acquisition and sampling, reference representation, evidence-linked question--answer annotation, review procedure, benchmark composition, and release.

\subsection{From \textsc{DocLayout-MM-RAG} to \textsc{DocLayout-MM-RAG Bench}}
\label{ssec:benchmark-provenance}

The original \textsc{DocLayout-MM-RAG} resource introduced the reference layout-element representation, persistent provenance scheme, evidence-linked annotation framework, and an initial collection of 30 Annual Reports containing 650 question--answer instances \cite{RN1929}. The present benchmark retains this representation and provenance framework, adds 20 Annual Reports with 441 instances and 30 Professional Services Reports with 468 instances, and subjects the inherited and newly added question--answer annotations to the same two-stage review procedure. The resulting benchmark contains 50 Annual Reports and 30 Professional Services Reports, with 650 inherited and 909 additional question--answer instances.

\subsection{Source Acquisition and Sampling}
\label{ssec:benchmark-construction}

Source-document acquisition and selection differed between the two source families, whereas the subsequent reference-representation, question--answer annotation, evidence-selection, and review procedures followed a common benchmark framework.

Annual Reports were drawn from the candidate pool established for the original \textsc{DocLayout-MM-RAG} resource through \textit{AnnualReports.com}\footnote{\url{https://www.annualreports.com/}} \cite{RN1929}. Following the same 5--55-page restriction, candidates were screened for heterogeneous detected composition: each of the \textsc{text}, \textsc{table}, and \textsc{image} modalities was required to account for at least 20\% of estimated detected content area. These proportions were derived from automatically detected document regions and define a detector-conditioned screening criterion, not a ground-truth characterisation of document modality. The threshold was used purposively to favour mixed-modality Annual Reports suitable for diagnostic evaluation.

\enlargethispage{-\baselineskip}%
Professional Services Reports were acquired on 15 February 2025 from publicly accessible PDF links on the UK PwC website\footnote{\url{https://www.pwc.co.uk/}}. Acquisition was deliberately broad and was not restricted by publication year. A total of 2{,}659 PDFs were downloaded, of which 898 satisfied the common 5--55-page restriction. The length-filtered Professional Services pool exhibited a different detected modality distribution from the Annual Report candidate pool. The Annual Report modality threshold was not imposed because applying the same criterion would have preferentially excluded documents from this source family.

Thirty Professional Services Reports were sampled randomly, without replacement, from the 898 length-eligible documents. No random seed was retained. A single author performed the subsequent technical-eligibility assessment, considering source-file quality, orientation, report format, source provenance, document structure, and whether the document could support reliable layout and question--answer annotation. Fourteen sampled documents failed this assessment and were replaced through further draws from the same eligible pool until 30 acceptable reports had been obtained. No purposive balancing or stratification by publication year, topic, document length, or layout composition was applied during this sampling stage.

For the Annual Report extension, the 30 reports inherited from the original resource were retained and were not resampled. The 20 additional reports were selected from the screened candidate pool without replacement; nine sampled reports failed the corresponding technical-eligibility assessment and were replaced. The technical-eligibility assessment in both source families was intended to remove source-file or processing conditions that prevented credible annotation; dense, unusual, or analytically difficult layouts were not, by themselves, grounds for exclusion.

The resulting benchmark is a curated diagnostic collection and is not intended to constitute a statistically representative sample of either source family. Because the two source families were acquired and selected using different procedures, comparisons between them are interpreted descriptively and not as population-level or causal effects of document genre.

\subsection{Reference Representation and Evidence-Linked QA Annotation}

Both source families use the reference representation introduced in the earlier \textsc{DocLayout-MM-RAG} work \cite{RN1929}. Each persistent reference element records document and page provenance, spatial extent, element type, coarse modality, page-local reading order, and structural context. Candidate regions were initially proposed automatically, then refined and reviewed before release. We treat the resulting representation as a human-refined reference; it is neither independently adjudicated nor assumed to constitute error-free ground truth.

Question--answer annotation followed a shared annotation framework across both source families, with source-family-specific instructions for question scope. Initial annotations were produced by 21 trained annotators who were separate from the paper authors; no paper author participated in the initial question--answer annotation. Annotators authored the questions, provided reference answers, assigned expected answer-form labels, and selected non-empty sets of supporting reference elements. Questions were required to be answerable from the associated source document, and the selected support was required to contain the evidence needed to answer and verify the question. Annotators followed written guidance and received structured training covering question formulation, answer formatting, and evidence selection. Supporting evidence could comprise one or more elements distributed across document regions, pages, or coarse modalities.

\begin{figure*}[!t]
\centering
\includegraphics[width=\textwidth]{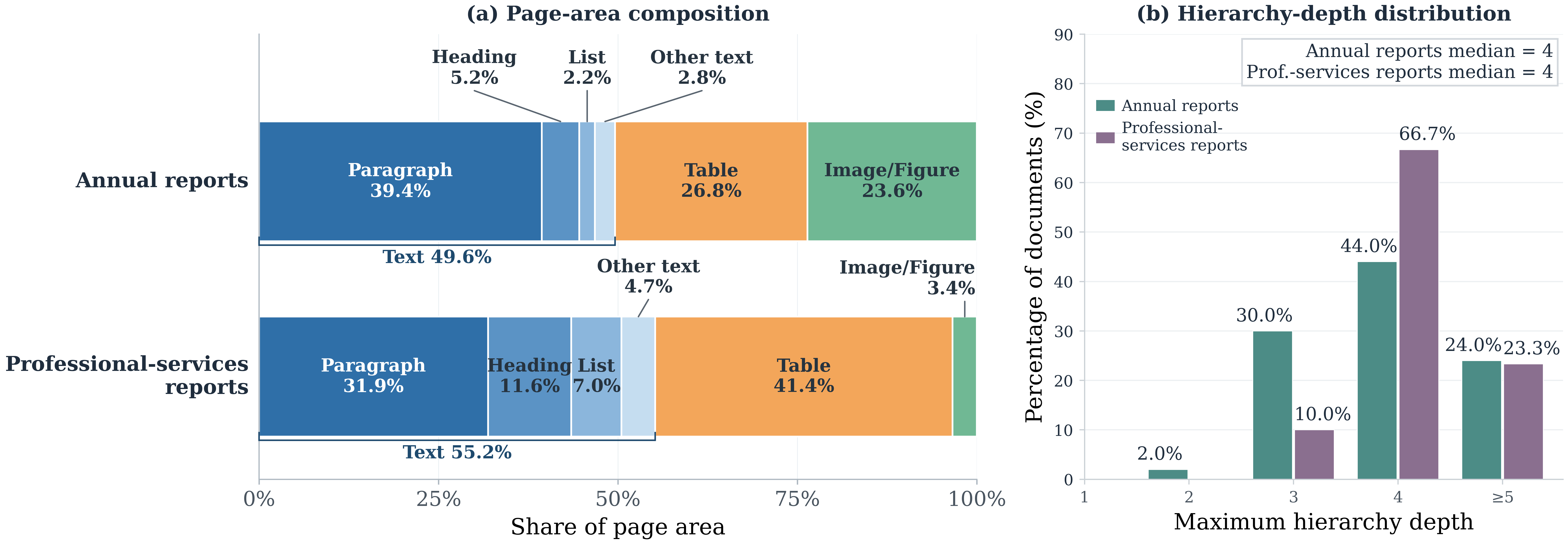}
\caption{Structural characteristics of the two benchmark source families: (a) detected page-area composition by element type and (b) distribution of maximum document hierarchy depth. Page-area values are detector-derived descriptive quantities.}\label{fig:source-family-structure}
\end{figure*}

Each benchmark instance links a source document \(d^{\star}\), paired document- and collection-scoped questions \(q_{\mathrm{doc}}\) and \(q_{\mathrm{col}}\), a reference answer \(a^{\star}\), an expected answer-form label \(t\), and a reference support set \(S_q\) containing persistent reference-element identifiers. The interpretation of \(S_q\) is formalised in Section~\ref{ssec:reference-provenance-mapping}.

Primary question-writing scope differed between the source families. Annual Report questions were authored and reviewed under collection scope and included source-identifying information where necessary to distinguish the intended report. Professional Services questions were authored and reviewed under document scope, where the relevant source report was assumed to have already been supplied. For each retained information need, a complementary formulation in the alternative scope was subsequently produced for release. Paired formulations were human-checked for semantic equivalence, ambiguity, information leakage, and inappropriate addition or removal of source-identifying information.

\subsection{Annotation Review and Adjudication}
\label{ssec:annotation-review}

A total of 1{,}676 question--answer instances, including inherited material, entered a two-stage review procedure; 1{,}559 were retained and 117 rejected. A first-stage author reviewer assessed question clarity and answerability, reference-answer correctness, answer-form consistency, source identification where required, and the completeness and precision of the linked reference support. Evidence links were reviewed explicitly because retrieval and generation evaluation depend on persistent reference-element identifiers. Following any required correction, a different author reviewer conducted the second-stage review and final adjudication.

The two stages provided sequential quality assurance and did not constitute blinded independent re-annotation; accordingly, no inter-reviewer agreement statistic is claimed.

\begin{figure*}[!t]
\centering
\includegraphics[width=\textwidth]{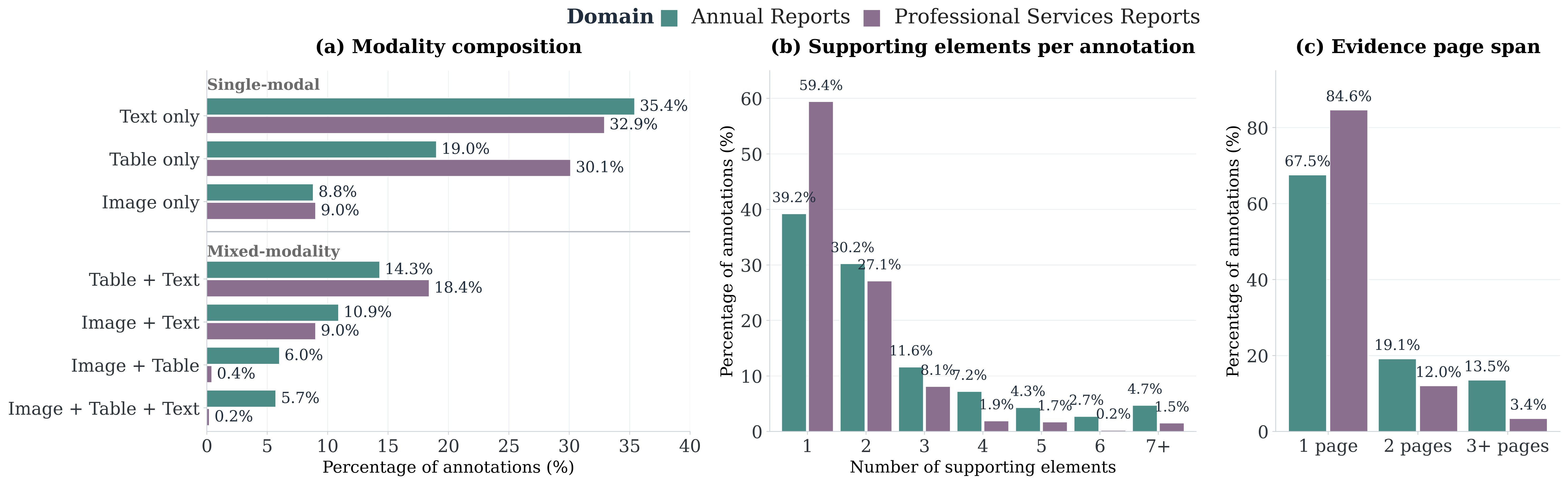}
\caption{Question–answer evidence characteristics by source family: (a) support-set modality composition, (b) number of supporting elements, and (c) evidence page span. Percentages are calculated within source family.}\label{fig:qa-layer-characteristics}
\end{figure*}

\subsection{Benchmark Composition and Evidence Characteristics}
\label{ssec:benchmark-composition}

Table~\ref{tab:benchmark-profile} summarises the principal composition of the benchmark.

\begin{table}[!t]
\caption{Composition of \textsc{DocLayout-MM-RAG Bench} by source family.}\label{tab:benchmark-profile}
\pubtable{3pt}
\begin{tabularx}{\columnwidth}{@{}>{\hsize=1.53\hsize\raggedright\arraybackslash}X>{\hsize=.74\hsize\centering\arraybackslash}X>{\hsize=1.07\hsize\centering\arraybackslash}X>{\hsize=.66\hsize\centering\arraybackslash}X@{}}
\toprule
\textbf{Characteristic}
& \shortstack{\textbf{Annual}\\\textbf{Reports}}
& \shortstack{\textbf{Professional}\\\textbf{Services}}
& \textbf{Overall} \\
\midrule
Documents & 50 & 30 & 80 \\
Question--answer instances & 1{,}091 & 468 & 1{,}559 \\
\quad Short answer & 653 & 215 & 868 \\
\quad True or false & 251 & 127 & 378 \\
\quad Long answer & 187 & 126 & 313 \\
Rendered pages & 1{,}293 & 556 & 1{,}849 \\
Reference elements & 19{,}513 & 6{,}247 & 25{,}760 \\
\bottomrule
\end{tabularx}
\end{table}

Figure~\ref{fig:source-family-structure} characterises the document structure of the two curated source families. In the detected page-area profile, Professional Services Reports contain a greater proportion of table, heading, and list area, whereas Annual Reports contain a greater proportion of paragraph and image/figure area. The distributions of maximum document structural depth differ primarily in their dispersion: both source families have a median maximum depth of 4, but Professional Services Reports are more concentrated at this level, whereas Annual Reports are distributed more broadly. These measurements describe the benchmark source families and should not be interpreted as intrinsic genre-level properties.

Figure~\ref{fig:qa-layer-characteristics} summarises the distributional characteristics of the question--answer evidence layer.

Within the benchmark, Annual Report questions more frequently require support distributed across multiple elements, pages, and modalities, whereas Professional Services Report questions more frequently rely on localised, table-oriented support. These differences describe the evidential composition of the two curated source families. Because their source-selection procedures and original question-writing scopes differ, they should not be interpreted as population-level differences or causal effects of document genre.

\subsection{Benchmark Package and Access}
\label{ssec:benchmark-release}

The benchmark package~\cite{brown2026doclayoutbench} contains the annotations, paired question formulations, provenance metadata and reconstruction utilities. The Data and Code Availability statement describes the scope of the release.

\section{Benchmark Tasks and Evaluation Protocol}
\label{sec:evaluation-design}

\subsection{Evaluation Overview}
\label{ssec:evaluation-overview}

The benchmark reports document-structure representation, supporting-evidence retrieval, and answer generation as distinct evaluation tracks and does not combine them into a composite score. Persistent element-level provenance anchors all three tracks, but representation errors are not treated as causes of retrieval errors unless an experiment explicitly propagates the evaluated representation. Retrieval and generation are connected directly through the evidence transformed into generator context, which allows retrieval-time support recovery to be distinguished from support retained after context construction.

\subsection{Reference Evidence and Provenance Mapping}
\label{ssec:reference-provenance-mapping}

For each benchmark question $q$, let $S_q$ denote the non-empty reference support set, comprising the reference elements used to construct and support the corresponding answer. These persistent reference support elements form the benchmark's common element-level evidential reference: system-produced regions are aligned to them spatially, retrieval units are projected to the reference elements they contain, and generation contexts retain the identifiers of the elements actually supplied. Systems may use representations and retrieval units that differ from the benchmark's element segmentation while remaining evaluable against the same reference support set.

Because each benchmark question and answer is constructed with reference to a designated source location, $S_q$ defines the reference support against which support recovery is evaluated. The support-recovery measures quantify the extent to which a system recovers the reference support elements in $S_q$. Failure to recover an element in $S_q$ constitutes failure to recover part of the designated reference support. Additional retrieved content may also be present, but it does not substitute for recovery of the designated support when computing these reference-based measures.

\subsection{RQ1: Document-Structure Representation}
\label{ssec:evaluation-document-representation}

RQ1 evaluates agreement between document-structure representations produced by evaluated systems and the benchmark's reference representation. Four dimensions are reported separately because they capture distinct failure modes: \emph{bounding-box localisation} (whether the spatial extents of document elements are correctly recovered), \emph{element-type classification} (whether aligned elements receive the correct element type), \emph{reading-order recovery} (whether aligned elements occur in the correct page-local reading order), and \emph{structural-depth recovery} (whether aligned elements receive the correct hierarchy level in the document). The benchmark records hierarchy levels but not explicit parent--child edges; the structural evaluation therefore concerns depth recovery rather than full tree reconstruction.

Six document-layout systems are evaluated at fixed, pre-specified operating points: YOLO26n-Doc, YOLO26s-Doc, and YOLO26m-Doc \cite{jocher2026yolo26}; DocLayout-YOLO trained on DocLayNet \cite{zhao2024doclayoutyolo,pfitzmann2022doclaynet}; Docling Heron \cite{livathinos2025doclinglayout}; and Ultralytics YOLOv10x \cite{wang2024yolov10}. Exact input sizes, confidence thresholds, checkpoint identifiers, deduplication settings, and run-level configurations were recorded in the study run manifest.

A single label-agnostic, one-to-one spatial correspondence is established between predicted and reference regions using intersection-over-union, with $\operatorname{IoU}\geq0.50$ defining a match. The same correspondence is reused for element-type, reading-order, and structural-depth evaluation, so localisation and semantic/structural errors remain separable. The deterministic assignment and tie-handling procedure is fixed and reused across the structural metrics.

Table~\ref{tab:representation-evaluation-design} summarises the four primary measures and their principal diagnostics. Localisation and element-type classification results are reported as page-macro aggregates in the executed benchmark. Structural-depth accuracy is page-macro, whereas Level MAE is calculated over matched elements. The primary scores are reported separately and are not averaged into a composite representation score.

\begin{table}[!t]
\caption{Primary RQ1 document-representation measures and diagnostics.}\label{tab:representation-evaluation-design}
\pubtable{4pt}
\begin{tabularx}{\columnwidth}{@{}>{\hsize=.74\hsize\raggedright\arraybackslash}X>{\hsize=1.0\hsize\raggedright\arraybackslash}X>{\hsize=1.26\hsize\raggedright\arraybackslash}X@{}}
\toprule
\textbf{Dimension} & \textbf{Primary measure} & \textbf{Diagnostics} \\
\midrule
Localisation
& Page-macro BBox-F1@0.50
& BBox-F1@0.75; matched mIoU \\
\addlinespace[3pt]
Element type
& Type Macro-F1
& Per-class P/R/F1; confusion matrix; typed F1 \\
\addlinespace[3pt]
Reading order
& Page-macro Kendall's $\tau$
& Exact-order rate; reference/predicted elements \\
\addlinespace[3pt]
Structural depth
& Page-macro Level Accuracy
& Element-micro Level MAE; reference/predicted elements \\
\bottomrule
\end{tabularx}
\end{table}

For predicted-element reading-order and structural-depth diagnostics, Docling Heron is used as the predicted-element backbone. This choice was results-informed rather than fixed prospectively: following the RQ1 localisation and element-type evaluation, Heron was selected because it achieved the highest Type Macro-F1 and typed end-to-end F1 in both source families. The resulting predicted-element pipeline then applies LLM-based reading-order recovery followed by either the deterministic Rule constructor or LLM-based structural-depth recovery. Parallel reference-element conditions provide a diagnostic reference-input setting. All reported reading-order and structural-depth metrics are computed solely from element geometry, labels, reading-order assignments, and hierarchy levels; OCR text is not used by the evaluation metrics.

For some LLM-based reference-element conditions, OCR-derived element text is additionally provided as an input when constructing reading-order or structural-depth predictions. Equivalent OCR input is not available in the corresponding predicted-element LLM runs. Comparisons between these reference- and predicted-element LLM conditions are therefore treated as diagnostic rather than as controlled estimates of the effect of replacing reference elements with predicted elements. LLM scores are conditional on valid page-level output, with failed pages excluded and valid-output coverage reported separately.

Question-conditioned support localisation is defined relative to $S_q$, with element-type, reading-order, and structural-depth diagnostics additionally examined on eligible support-bearing elements.

\subsection{RQ2: Supporting-Evidence Retrieval}
\label{ssec:evaluation-retrieval}

RQ2 evaluates the recovery of question-specific supporting evidence under collection-level retrieval. The primary retrieval target for question \(q\) is the reference support set \(S_q\), defined in Section~\ref{ssec:reference-provenance-mapping}. Retrieval systems are not required to operate on the benchmark's reference-element segmentation. Instead, each retrieved unit is projected through persistent provenance to the subset of reference elements that it contains or represents. This permits direct comparison between systems operating over individual elements, structurally expanded units, multimodal element-derived representations, and rendered document pages while maintaining the benchmark's common element-level evidential reference.

For a question \(q\), let \(R_q^{(k)}\) denote the top-\(k\) ranked retrieval units and \(P(r)\) the benchmark reference elements associated with retrieved unit \(r\). The support recovered by depth \(k\) is
\[
\widehat{S}_q^{(k)}
=
S_q \cap
\bigcup_{r \in R_q^{(k)}} P(r),
\]
and Support Coverage is defined as
\[
\operatorname{SCov@}k(q)
=
\frac{|\widehat{S}_q^{(k)}|}{|S_q|}.
\]
SCov@\(k\) therefore measures the proportion of the question's reference support elements recovered within the top-\(k\) retrieval units, irrespective of the segmentation or granularity used by the retrieval system. The main evaluation reports SCov at \(k\in\{1,5,10\}\), macro-averaged across questions. Complete Support Recall at the primary depth, CSR@10, records whether all elements in \(S_q\) are recovered within the top 10 retrieval units. MRR records the reciprocal rank of the first retrieved unit whose provenance overlaps \(S_q\), thereby providing a complementary measure of how early supporting evidence first appears in the ranking.

The prespecified primary retrieval depth is \(k=10\), with SCov@10 treated as the principal support-recovery measure. SCov@1 and SCov@5 are additionally reported in the main retrieval table to show how recovery of the reference support set develops with ranking depth, while CSR@10 distinguishes partial support recovery from complete recovery at the primary depth. The use of fixed rank depths allows retrieval configurations with different unit constructions to be evaluated against the same element-level evidential reference; however, the interpretation of \(k\) remains unit-dependent. Retrieving ten individual elements, ten structurally expanded units, or ten rendered pages does not imply an equal quantity of source content. Accordingly, SCov@\(k\) and CSR@10 quantify recovery of the common reference support set under a fixed ranked-output budget, but should not be interpreted as measures of equal computational, token, or contextual cost across retrieval-unit types.

The retrieval study evaluates a set of configurations spanning retrieval model, retrieval-unit construction, structural representation, modality treatment, sequential window or section granularity, cross-section behaviour, metadata inclusion, hierarchy treatment, and selected visual-encoder or fusion variants. For collection-level evaluation, every benchmark instance is queried using the collection-scoped formulation \(q_{\mathrm{col}}\) against a single candidate corpus containing retrieval units from all 80 benchmark documents simultaneously.

Unless otherwise stated, retrieval constructions that form character windows use a default maximum window length of 2,000 characters with 400 characters of overlap. This default applies to fixed and recursive element streams, flat and level-2 section windows, breadcrumb-augmented sections, and hierarchical-overlap units. Single-element retrieval preserves each element as one unit when its text is at most 2,000 characters; only longer elements are divided into character windows, using the same 2,000-character maximum and 400-character overlap. Page-based retrieval is handled separately: ColPali and ColQwen2 \cite{Faysse2024ColPali,vidoreColQwen2V10} operate on complete rendered pages without a character cap, whereas other page-level text runs retain a whole page when its text is at most 2,000 characters and split only longer pages. Window-size and overlap ablations depart explicitly from the 2,000/400 default.

Five retrieval-derived conditions are carried forward to RQ3: lexical and dense element streams, dense hierarchical-overlap retrieval, element-derived multimodal hierarchical retrieval, and direct page-image retrieval. Their selection and downstream construction are defined in Section~\ref{ssec:evaluation-generation}.

\subsection{RQ3: Answer Generation under Controlled Evidence}
\label{ssec:evaluation-generation}

RQ3 evaluates downstream answer generation under a compact set of evidence conditions derived from the RQ2 retrieval study. Its purpose is not to re-evaluate retrieval performance, but to examine how evidence produced by different retrieval strategies is represented in the final generator context and how LLM-as-a-judge accuracy varies across those conditions.

A single fixed \texttt{gemini/gemini-3.8-flash} generator \cite{google2026gemini38flash} and decoding configuration are used throughout. The model identifier, prompts, evidence construction, and decoding settings are retained, but no immutable provider-side model revision was recorded; the procedure is therefore reproducible while exact historical reproduction of the hosted model state cannot be guaranteed. This reduces variation attributable to the generation model within the executed study. Comparisons are therefore made between complete evidence conditions rather than interpreted as isolated causal effects of individual retrieval factors, because the propagated conditions can differ simultaneously in retrieval model, retrieval-unit construction, representation, and modality.

Five retrieval-derived conditions are selected using three criteria: RQ2 support recovery at the primary depth (SCov@10), coverage of the principal retrieval and evidence families, and suitability for interpretable downstream comparison. The subset is therefore results-informed but is not defined as the five highest-scoring RQ2 configurations. A no-evidence control and a reference-support oracle provide complementary reference conditions. Table~\ref{tab:generation-evidence-conditions} summarises the resulting design.

\begin{table*}[!t]
\caption{Evidence conditions used for RQ3. Five retrieval-derived conditions are evaluated alongside a no-evidence control and a reference-support oracle.}\label{tab:generation-evidence-conditions}
\pubtable{6pt}
\begin{tabularx}{\textwidth}{@{}l>{\raggedright\arraybackslash}Xl@{}}
\toprule
\textbf{Condition} &
\textbf{Retrieval / evidence configuration} &
\textbf{Role} \\
\midrule
No evidence
& Question only
& Control \\
Lexical element stream
& BM25 \cite{RN1922} over element-stream chunks
& Lexical baseline \\
Dense element stream
& Qwen3 Dense \cite{qwen3embedding} over element-stream chunks
& Dense text \\
Dense hierarchical overlap
& Qwen3 Dense \cite{qwen3embedding} over hierarchical-overlap chunks
& Structure-aware \\
Multimodal hierarchical
& Qwen3-VL \cite{qwen3vlembedding} over text/image/table hierarchical units
& Multimodal \\
Direct page image
& ColQwen2 \cite{Faysse2024ColPali,vidoreColQwen2V10} over rendered document pages
& Page retrieval \\
Reference-support oracle
& Reference support set $S_q$
& Oracle \\
\bottomrule
\end{tabularx}
\end{table*}

The dense element-stream and dense hierarchical-overlap conditions retain the corresponding RQ2 window setting, while direct ColQwen2 supplies complete rendered page images. Chunk-size effects remain part of RQ2 rather than being re-optimised during generation.

The no-evidence control supplies the question without retrieved document evidence and explicitly permits the fixed generator to use its parametric knowledge. Its system instruction therefore differs from the evidence-bearing conditions, which instruct the generator to answer only from supplied context; for true/false questions, the control also permits an \texttt{I do not know} response. The condition is consequently treated as a designed generator-only reference rather than as a strictly prompt-matched evidence ablation. Retrieval-time support coverage is not defined for this condition, while supplied support coverage is exactly zero because no document evidence enters the generator context.

For each retrieval-derived condition, the top-10 output is converted to generator context in retrieval-rank order, with repeated element identifiers deduplicated. Textual and structure-aware conditions use OCR-derived text, the element-derived multimodal condition combines OCR text with element crops, and direct page-image retrieval supplies complete rendered pages. No explicit input-token truncation or summarisation is applied.

Persistent provenance is retained throughout context construction. Let $A_q$ denote the set of reference-element identifiers represented in the final context actually supplied to the generator after deduplication and modality-specific context construction. Supplied Support Coverage is defined as
\[
\operatorname{SupSCov}(q)
=
\frac{|S_q \cap A_q|}{|S_q|}.
\]
For direct page-image retrieval, a supplied page is projected to all benchmark reference elements from the question's source document whose page number matches that retrieved page; $A_q$ is the union of those page-matched element identifiers across the pages supplied to Gemini. SupSCov therefore differs from retrieval-time SCov@10: SCov@10 measures support recovered among the top-10 ranked retrieval units, whereas SupSCov measures how much of that support is represented in the final generator context.

The reference-support oracle supplies $S_q$ directly to the same fixed generator, with text represented as OCR-derived text and tables and figures as crops. It is a privileged reference condition, not a theoretical upper bound: retrieved and oracle conditions can differ in evidence representation, $S_q$ is non-exhaustive, and the generator can still fail when the designated reference support is available.

Generation performance is evaluated using \emph{LLM-as-a-judge accuracy}, defined as the proportion of generated responses classified by the evaluation procedure as semantically matching the benchmark reference answer. True/false responses are first evaluated using the deterministic rule where applicable; unresolved cases are judged using \texttt{gpt-5.6-luna} \cite{openai2026gpt56luna}. The LLM judge receives only the benchmark question, reference answer, expected answer-form label where available, and generated response. It does not receive the retrieved or oracle context, page images, element crops, support identifiers, retrieval scores, or evidence-condition identity. The metric operationalises semantic agreement with the reference answer while respecting the expected answer form, independently of the evidence condition supplied to the generator. No independent human-validation analysis of the LLM judge is reported in the present study; LLM-as-a-judge accuracy is consequently treated as an evaluator-defined benchmark outcome rather than as an independently human-adjudicated assessment.

All generation conditions produce one response per question with temperature set to 0.0 and a maximum output length of 1,024 tokens; remaining sampling controls follow provider defaults where not explicitly configured. Results are reported as descriptive point estimates over the fixed benchmark.

\section{Benchmark Evaluation Results}

\subsection{RQ1: Document-Structure Representation}
\label{ssec:results-document-representation}

\paragraph{Spatial localisation and element-type classification}
Page-macro BBox-F1@0.50 remained at or above 80\% for every detector/source-family combination, while matched-region mIoU varied little across systems (Table~\ref{tab:rq1-geometry-typing}). Element-type classification showed greater variation. Docling Heron achieved the highest Type Macro-F1 and typed end-to-end F1 in both source families, despite broadly comparable localisation among several detectors. On this basis, Heron was used as the representative predicted-element backbone for the subsequent reading-order and structural-depth diagnostics. This is an experimental choice within the present benchmark and does not imply universal superiority.

\begin{table}[!t]
\caption{RQ1 localisation and element-type results (\%). BBox-F1 and mIoU use label-agnostic matching; Typed F1 additionally requires the mapped element type to be correct. All values use page-macro aggregation.}\label{tab:rq1-geometry-typing}
\pubtable{2pt}
\begin{tabularx}{\columnwidth}{@{}l>{\hsize=.93\hsize\centering\arraybackslash}X>{\hsize=.93\hsize\centering\arraybackslash}X>{\hsize=1.0\hsize\centering\arraybackslash}X>{\hsize=.98\hsize\centering\arraybackslash}X>{\hsize=1.16\hsize\centering\arraybackslash}X@{}}
\toprule
\multicolumn{6}{c}{\textbf{Annual Reports}} \\
\cmidrule(lr){1-6}
\textbf{System}
& \textbf{\shortstack{F1\\@.50}}
& \textbf{\shortstack{F1\\@.75}}
& \textbf{mIoU}
& \textbf{\shortstack{Type\\F1}}
& \textbf{\shortstack{Typed\\F1}} \\
\midrule
YOLO26n-Doc
& 83.3 & 73.5 & 88.8 & 62.0 & 69.4 \\
YOLO26s-Doc
& 84.3 & 75.1 & 89.2 & 62.4 & 69.9 \\
YOLO26m-Doc
& 85.4 & 75.2 & 88.8 & 57.7 & 70.6 \\
DocLayout-YOLO
& \textbf{86.0} & 75.1 & 88.7 & 55.0 & 70.4 \\
Docling Heron
& 85.3 & 74.3 & 88.5 & \textbf{65.0} & \textbf{71.6} \\
YOLOv10x
& 82.5 & 72.6 & \textbf{89.4} & 59.3 & 66.6 \\
\midrule
\multicolumn{6}{c}{\textbf{Professional Services}} \\
\cmidrule(lr){1-6}
\textbf{System}
& \textbf{\shortstack{F1\\@.50}}
& \textbf{\shortstack{F1\\@.75}}
& \textbf{mIoU}
& \textbf{\shortstack{Type\\F1}}
& \textbf{\shortstack{Typed\\F1}} \\
\midrule
YOLO26n-Doc
& 83.2 & 77.2 & 90.6 & 55.7 & 70.1 \\
YOLO26s-Doc
& 84.5 & 80.4 & 90.7 & 52.2 & 74.0 \\
YOLO26m-Doc
& 84.9 & 79.9 & 90.6 & 56.7 & 69.7 \\
DocLayout-YOLO
& 84.2 & 78.3 & 90.7 & 57.9 & 71.6 \\
Docling Heron
& \textbf{89.3} & \textbf{82.1} & 90.3
& \textbf{59.9} & \textbf{77.9} \\
YOLOv10x
& 80.0 & 73.4 & \textbf{90.8} & 45.7 & 59.3 \\
\bottomrule
\end{tabularx}
\end{table}

\paragraph{Preservation of question-relevant support}
Question-macro support-localisation recall ranged from 87.3\% to 96.8\% across detector and source-family combinations (Table~\ref{tab:rq1-support-localisation}). Recall was higher for Professional Services than for Annual Reports for all six detectors. The highest recall also differed by source family: DocLayout-YOLO achieved 91.5\% on Annual Reports, whereas Docling Heron achieved 96.8\% on Professional Services. These results indicate that most reference support elements remained spatially available after localisation, although missed elements remain a potential upstream constraint.

\begin{table}[!t]
\caption{Question-macro support-localisation recall. Each benchmark question receives equal weight.}\label{tab:rq1-support-localisation}
\pubtable{4pt}
\begin{tabularx}{\columnwidth}{@{}l*{2}{>{\centering\arraybackslash}X}@{}}
\toprule
\textbf{Detector}
& \textbf{\shortstack{Annual\\Reports}}
& \textbf{\shortstack{Professional\\Services}} \\
\midrule
YOLO26n-Doc      & 88.2\% & 91.0\% \\
YOLO26s-Doc      & 90.4\% & 93.8\% \\
YOLO26m-Doc      & 90.5\% & 92.7\% \\
DocLayout-YOLO   & \textbf{91.5\%} & 94.0\% \\
Docling Heron    & 89.6\% & \textbf{96.8\%} \\
YOLOv10x         & 87.3\% & 89.4\% \\
\bottomrule
\end{tabularx}
\end{table}

\paragraph{Reading-order recovery}
LLM-based reading-order recovery achieved higher scores than the deterministic heuristics in both source families, with Kendall's $\tau$ ranging from 0.966 to 0.997 across the reference- and predicted-element conditions (Table~\ref{tab:rq1-order}). Performance was similarly high under both conditions. The slightly higher scores observed for predicted elements should not be interpreted as an improvement caused by automatic detection, because prediction changes the subset of reference elements eligible for scoring. LLM results are additionally conditional on successful execution; valid-output coverage and metric-specific eligibility are reported separately.

\begin{table}[!t]
\caption{Reading-order recovery for reference and predicted elements. Predicted elements use Docling Heron detections; LLM results are conditional on successful execution.}\label{tab:rq1-order}
\pubtable{3pt}
\begin{tabularx}{\columnwidth}{@{}l*{2}{>{\hsize=.8\hsize\centering\arraybackslash}X>{\hsize=1.2\hsize\centering\arraybackslash}X}@{}}
\toprule
\multicolumn{5}{c}{\textbf{Annual Reports}} \\
\cmidrule(lr){1-5}
\textbf{Orderer}
& \multicolumn{2}{c}{\textbf{Reference}}
& \multicolumn{2}{c}{\textbf{Predicted}} \\
\cmidrule(lr){2-3}\cmidrule(lr){4-5}
& $\tau$ & Exact (\%)
& $\tau$ & Exact (\%) \\
\midrule
Spatial
& 0.732 & 30.5 & 0.735 & 35.8 \\
Layout-aware
& 0.709 & 20.7 & 0.755 & 26.0 \\
Column-greedy
& 0.756 & 25.2 & 0.822 & 39.0 \\
LLM-based
& \textbf{0.966} & \textbf{82.3}
& \textbf{0.973} & \textbf{84.1} \\
\midrule
\multicolumn{5}{c}{\textbf{Professional Services}} \\
\cmidrule(lr){1-5}
\textbf{Orderer}
& \multicolumn{2}{c}{\textbf{Reference}}
& \multicolumn{2}{c}{\textbf{Predicted}} \\
\cmidrule(lr){2-3}\cmidrule(lr){4-5}
& $\tau$ & Exact (\%)
& $\tau$ & Exact (\%) \\
\midrule
Spatial
& 0.889 & 61.8 & 0.906 & 74.9 \\
Layout-aware
& 0.755 & 33.5 & 0.757 & 40.3 \\
Column-greedy
& 0.914 & 70.2 & 0.939 & 74.9 \\
LLM-based
& \textbf{0.996} & \textbf{96.7}
& \textbf{0.997} & \textbf{97.6} \\
\bottomrule
\end{tabularx}
\end{table}

\paragraph{Structural-depth recovery}
Structural-depth recovery was substantially lower under the predicted-element pipeline. With reference elements, the LLM-based procedure achieved Level Accuracy of 73.7\% for Annual Reports and 91.2\% for Professional Services Reports; under the Heron $\rightarrow$ LLM-based reading-order recovery pipeline, accuracy fell to 28.7\% and 31.3\%, respectively (Table~\ref{tab:rq1-depth}). Because the predicted condition also lacks the benchmark OCR text supplied with reference elements, this reduction cannot be attributed to detection and typing alone. Diagnostics restricted to reference support elements show the same pattern. Question-relevant regions can remain spatially recoverable even when their higher-level structural placement is unreliable.

\begin{table}[!t]
\caption{Structural-depth recovery for reference and predicted elements. Accuracy is page-macro; MAE is calculated over matched elements.}\label{tab:rq1-depth}
\pubtable{3pt}
\begin{tabularx}{\columnwidth}{@{}l*{2}{>{\hsize=1.1\hsize\centering\arraybackslash}X>{\hsize=.9\hsize\centering\arraybackslash}X}@{}}
\toprule
\multicolumn{5}{c}{\textbf{Annual Reports}} \\
\cmidrule(lr){1-5}
\textbf{Constructor}
& \multicolumn{2}{c}{\textbf{Reference}}
& \multicolumn{2}{c}{\textbf{Predicted}} \\
\cmidrule(lr){2-3}\cmidrule(lr){4-5}
& Acc. (\%) & MAE
& Acc. (\%) & MAE \\
\midrule
Rule
& 32.3 & 1.20 & 31.5 & 1.27 \\
LLM-based
& \textbf{73.7} & \textbf{0.31}
& 28.7 & \textbf{1.00} \\
\midrule
\multicolumn{5}{c}{\textbf{Professional Services}} \\
\cmidrule(lr){1-5}
\textbf{Constructor}
& \multicolumn{2}{c}{\textbf{Reference}}
& \multicolumn{2}{c}{\textbf{Predicted}} \\
\cmidrule(lr){2-3}\cmidrule(lr){4-5}
& Acc. (\%) & MAE
& Acc. (\%) & MAE \\
\midrule
Rule
& 35.6 & 1.13 & 33.8 & 1.17 \\
LLM-based
& \textbf{91.2} & \textbf{0.14}
& 31.3 & \textbf{0.99} \\
\bottomrule
\end{tabularx}
\end{table}

\subsection{RQ2: Supporting-Evidence Retrieval}
\label{ssec:results-evidence-retrieval}

Table~\ref{tab:retrieval-results-main} reports the five retrieval configurations propagated to RQ3 together with targeted comparator configurations that contextualise retrieval-unit construction, structural packaging, element-derived multimodal representation, and page-level retrieval at the prespecified primary depth $k=10$.

\begin{table*}[!t]
\caption{Selected collection-level supporting-evidence retrieval results at the prespecified primary depth $k=10$. The table includes the five conditions propagated to RQ3 and targeted comparator configurations. SCov@10 is the primary evidence-recovery measure; CSR@10 records complete support recovery. Boldface marks the highest value within each retrieval family shown.}\label{tab:retrieval-results-main}
\pubtable{4pt}
\begin{tabularx}{\textwidth}{@{}lll*{5}{>{\centering\arraybackslash}X}@{}}
\toprule
\textbf{Family}
& \textbf{Retriever / representation}
& \textbf{Retrieval unit / setting}
& \textbf{MRR}
& \textbf{\shortstack{SCov\\@1}}
& \textbf{\shortstack{SCov\\@5}}
& \textbf{\shortstack{SCov\\@10}}
& \textbf{\shortstack{CSR\\@10}} \\
\midrule
Flat text
& BM25
& Single element
& 0.209
& 0.106
& 0.175
& 0.222
& 0.149 \\
& BM25
& Element stream
& 0.502
& 0.306
& 0.566
& 0.675
& 0.592 \\
& Dense Qwen3
& Single element
& 0.315
& 0.159
& 0.309
& 0.374
& 0.287 \\
& Dense Qwen3
& Element stream
& \textbf{0.562}
& \textbf{0.327}
& \textbf{0.652}
& \textbf{0.788}
& \textbf{0.710} \\
\addlinespace[2pt]
\midrule
Structure-aware
& Dense + structure metadata
& Section level 2
& 0.542
& 0.309
& 0.637
& 0.761
& 0.670 \\
& Dense + structure metadata
& Hierarchical overlap
& \textbf{0.555}
& \textbf{0.323}
& \textbf{0.644}
& \textbf{0.769}
& \textbf{0.681} \\
\addlinespace[2pt]
\midrule
Element-derived
& Qwen3-VL text only
& Hierarchical overlap
& \textbf{0.552}
& \textbf{0.329}
& \textbf{0.640}
& \textbf{0.773}
& \textbf{0.686} \\
multimodal & Qwen3-VL table-as-text
& Hierarchical overlap
& 0.549
& 0.324
& 0.635
& 0.764
& 0.670 \\
& Qwen3-VL combined
& Hierarchical overlap
& 0.536
& 0.313
& 0.628
& 0.751
& 0.661 \\
\addlinespace[2pt]
\midrule
Page retrieval
& Dense Qwen3 text
& Page
& 0.480
& 0.266
& 0.572
& 0.700
& 0.611 \\
& ColPali late interaction
& Rendered page
& 0.559
& 0.320
& 0.597
& 0.726
& 0.664 \\
& ColQwen2 late interaction
& Rendered page
& \textbf{0.648}
& \textbf{0.446}
& \textbf{0.722}
& \textbf{0.827}
& \textbf{0.763} \\
\bottomrule
\end{tabularx}
\end{table*}

\paragraph{Retrieval-unit construction and contextual extent}
Element-stream retrieval improved support recovery substantially over single-element retrieval for both BM25 and Dense Qwen3. SCov@10 increased from 0.222 to 0.675 for BM25 and from 0.374 to 0.788 for Dense Qwen3 (Table~\ref{tab:retrieval-results-main}); CSR@10 showed the same pattern. Because stream units expose more neighbouring source content, these are fixed-rank configuration comparisons rather than equal-context comparisons.

\paragraph{Structure and multimodal representation}
The reported structure-aware conditions reached SCov@10 of 0.761--0.769, while Qwen3-VL hierarchical-overlap variants ranged from 0.751 to 0.773. None exceeded the Dense Qwen3 element-stream value of 0.788, so the evaluated structure-aware and element-derived multimodal variants did not consistently improve support recovery over the Dense Qwen3 element-stream baseline.

\paragraph{Page-level retrieval}
Among page-level configurations, SCov@10 was 0.700 for Dense Qwen3 page text, 0.726 for ColPali, and 0.827 for ColQwen2; ColQwen2 also achieved the highest CSR@10 in this family (0.763).

\subsection{RQ3: Answer Generation}
\label{ssec:results-generation}

Table~\ref{tab:generation-results-main} reports support retained in the final generator context and LLM-as-a-judge accuracy for the no-evidence control, five retrieval-derived evidence conditions, and reference-support oracle under the fixed generation protocol defined in Section~\ref{ssec:evaluation-generation}. The ordering mirrors the experimental design so that the control, principal evidence families, and oracle can be read as distinct diagnostic conditions rather than as a generation-model comparison.

\begin{table}[!t]
\caption{RQ3 generation results with the fixed generator. SupSCov measures reference support represented in the final context; Acc. denotes LLM-as-a-judge accuracy, i.e., the percentage of responses classified as semantically matching the reference answer. Oracle SupSCov is measured from the constructed context.}\label{tab:generation-results-main}
\pubtable{4pt}
\begin{tabularx}{\columnwidth}{@{}l*{2}{>{\centering\arraybackslash}X}@{}}
\toprule
\textbf{Evidence condition}
& \textbf{SupSCov}
& \textbf{Acc. (\%)} \\
\midrule
No evidence
& 0.0000 & 22.19 \\
Lexical element stream
& 0.6753 & 74.86 \\
Dense element stream
& 0.7884 & 82.23 \\
Dense hierarchical overlap
& 0.7686 & 81.85 \\
Multimodal hierarchical
& 0.7516 & 81.01 \\
Direct page image
& 0.8267 & 87.24 \\
Reference-support oracle
& 1.0000 & 92.82 \\
\bottomrule
\end{tabularx}
\end{table}

\paragraph{No-evidence control}
With no retrieved document evidence, LLM-as-a-judge accuracy was 22.19\%. This is a generator-only reference condition; because its information-source instruction differs from the evidence-bearing conditions, contrasts with it are descriptive rather than evidence-only causal effects.

\paragraph{LLM-as-a-judge accuracy under retrieved evidence}
All five retrieval-derived evidence conditions exceeded the no-evidence control on LLM-as-a-judge accuracy. Direct page-image retrieval produced the highest retrieved-condition accuracy (87.24\%), whereas the lexical element stream produced the lowest (74.86\%); the remaining conditions lie between these endpoints as reported in Table~\ref{tab:generation-results-main}. Across the five retrieved conditions, the ordering of mean SupSCov matches the ordering of LLM-as-a-judge accuracy. This condition-level pattern is descriptive and is not presented as a question-level inferential relationship.

\paragraph{Reference-support oracle}
Under the reference-support oracle condition, LLM-as-a-judge accuracy was 92.82\%, 5.58 percentage points above the highest retrieved-condition accuracy. The remaining responses were classified by the evaluation procedure as not semantically matching the reference answer even when the reference support set was supplied directly; retrieval is not the only potential source of downstream mismatch.

\section{Discussion}
\label{sec:discussion}

\subsection{Integrated Cross-Track Interpretation}

The benchmark combines document-structure evaluation with question-conditioned support diagnostics, distinguishing the spatial preservation of designated answer evidence from the quality of its representation. In RQ1, question-macro support-localisation recall ranged from 87.3\% to 96.8\%, indicating that most reference support elements could be spatially matched to detected regions. However, this high spatial recall coexisted with weaker element-type classification and substantially lower LLM-based structural-depth accuracy in the predicted-element conditions than in the reference-element conditions. Spatial preservation of question-relevant regions therefore provides only a partial account of representation quality. The benchmark complements the multidimensional structural evaluation used in Comp-HRDoc and MPDocBench-Parse \cite{wang2024comphrdoc,zhou2026mpdocbenchparse} by additionally assessing preservation of the reference evidence designated to support individual questions. Because RQ1 outputs were not propagated through retrieval and generation in the principal experiment, these findings diagnose representation limitations without establishing their effects on downstream support recovery or answer accuracy.

\enlargethispage{\baselineskip}%
RQ2 shows that retrieval-unit construction is part of the experimental condition. Element-stream retrieval produced higher Support Coverage than single-element retrieval for both BM25 and Dense Qwen3. A fixed depth of \(k=10\) does not provide an equal information budget across individual elements, expanded units, and complete pages. Coarser units may expose more source material per ranked item; SCov therefore measures support recovery under the specified retrieval configuration and should not be interpreted as a context-normalised measure of ranking efficiency. Persistent element-level provenance makes this heterogeneity explicit by preserving a common element-level evidential reference across different retrieval representations.

\enlargethispage{\baselineskip}%
\looseness=-1 The structure-aware and element-derived multimodal runs likewise showed no consistent advantage over their text-based counterparts. Within the evaluated Qwen3-VL hierarchical-overlap conditions, the text-only representation recorded higher SCov@10 than the table-as-text and combined variants. This finding does not imply that structure or multimodality is intrinsically unhelpful; their contribution depends on how information is encoded, segmented, ranked, and incorporated into retrieval units. Direct page-image retrieval provides a complementary case: ColQwen2 achieved the highest observed SCov@10 and CSR@10 among the reported page-retrieval configurations, but page granularity, retrieval architecture, visual representation, and information budget change simultaneously. The result identifies a high-performing evaluated configuration, but does not constitute a controlled demonstration that page retrieval is inherently superior.

\looseness=-1 RQ3 further separates support recovery from evidence use. Retrieval-time SCov measures reference support present among ranked outputs, SupSCov measures reference support represented in the final generator context, and LLM-as-a-judge accuracy measures the evaluated answer outcome. These interfaces are not interchangeable: support can be recovered but omitted or altered during context construction, and supplied evidence need not yield a correct answer. The precision remained below 100\% even when the designated reference support was provided, demonstrating that incomplete retrieval alone cannot explain all downstream mismatches. Across the five retrieval-derived generation conditions, the higher mean SupSCov was accompanied by a higher accuracy of LLM-as-a-judge, although the conditions differ simultaneously in architecture, retrieval unit, representation and context form. The resulting pattern is descriptive: evidence availability and answer accuracy are related but analytically distinct benchmark outcomes.

\subsection{Implications for Benchmark Design and System Evaluation}

\looseness=-1 Persistent question-conditioned reference elements provide a common element-level evidential reference without assuming that heterogeneous retrieval budgets are equivalent. These results support reporting document-structure representation, supporting-evidence retrieval, supplied-evidence, and answer outcomes separately, together with the granularity and contextual extent of retrieval units. Claims about gains from structure, multimodality, or visual retrieval require matched comparisons wherever possible. When retrieved material is transformed before generation, reporting both SCov and SupSCov distinguishes support recovered at retrieval time from support represented in the final generator context. Future comparisons could additionally use token-, page-, or other modality-appropriate budget controls.

\subsection{Scope, Limitations and Future Evaluation}

Several limitations constrain interpretation. First, the benchmark contains two curated corporate-report families rather than a representative sample of visually structured documents. Their acquisition, selection, and original question-authoring scopes differ, and the Professional Services component comes from one publishing organisation; source-family differences are interpreted descriptively and not as causal genre effects.

The observed question--answer characteristics should also be interpreted in relation to the documents from which the questions were authored. Question formulation, expected answer form, and the spatial and modal composition of supporting evidence are necessarily conditioned by the information, layout structures, and evidential relationships available within a source document. Consequently, differences in the question--answer layer across the two source families reflect an interaction between document characteristics and annotation scope rather than an independent property of document genre alone.

Second, the layouts are human-refined references rather than independently adjudicated ground truth, and each \(S_q\) records a designated sufficient support set rather than every semantically valid set of evidence. SCov, CSR, and SupSCov measure recovery relative to that reference support. The two-stage review procedure provides quality assurance but not an estimate of independent inter-reviewer reliability.

Third, LLM-based structural results are conditional on valid page-level execution, while generation uses one fixed generator and a compact, results-informed retrieval subset. LLM-as-a-judge accuracy measures semantic agreement with the reference answer under the specified evaluation procedure. Results are descriptive point estimates, and small differences between closely performing conditions should be interpreted cautiously.

Finally, only the retrieval-to-generation interface is directly propagated in the main cross-stage experiment, so RQ1 discrepancies are not demonstrated causes of RQ2 outcomes. Future work could propagate alternative document representations through matched retrievers and extend the current retrieval study with additional segmentations, rerankers, multimodal encoders, context-selection strategies, and matched information-budget controls.

\section{Conclusion}
\label{sec:conclusion}

\textsc{DocLayout-MM-RAG Bench} extends the earlier \textsc{DocLayout-MM-RAG} resource into an 80-document, 1{,}559-instance benchmark and applies a common two-stage review procedure to inherited and newly added annotations. The benchmark evaluates document-structure representation, supporting-evidence retrieval, and answer generation. Persistent element-level provenance provides a common element-level evidential reference across these tracks while allowing evaluated systems to retain alternative internal representations and retrieval units.

The experiments show that spatial, semantic, structural, evidential, and generative outcomes are related but non-equivalent. Structural-depth recovery was substantially weaker in the evaluated predicted-element pipeline; retrieval was sensitive to unit construction and contextual extent, with no consistent advantage from the evaluated structure-aware or element-derived multimodal variants; and LLM-as-a-judge accuracy increased from 22.19\% without document evidence to 74.86--87.24\% across retrieved-evidence conditions and 92.82\% under the reference-support oracle. The benchmark is intended as a diagnostic resource for identifying where question-relevant evidence is preserved, recovered, retained, or lost, without reducing document-RAG behaviour to a single score.

\backmatter

\bmhead{Supplementary information} Online Re\-source 1 accompanies this preprint as an ancillary PDF. It describes benchmark construction and evaluation, reports all 98 retrieval runs in Table~S7 and gives the model prompts and execution protocols in Section~S9.

\section*{Declarations}

\subsection*{Funding}

This research was supported by the Advanced Research and Engineering Centre (ARC) in Northern Ireland, funded by PwC and
Invest NI. The views expressed are those of the authors and do not
necessarily represent those of ARC or the funding organisations.

\subsection*{Competing Interests}
The authors have no competing interests to declare that are
relevant to the content of this article.

\subsection*{Ethics Approval and Consent to Participate}

Ethical approval for the human-participant annotation activities
underlying this research was granted by the Faculty of Engineering and Physical Sciences Research Ethics Committee at Queen's University Belfast (REC reference EPS 25\_27). Participation was based on informed consent. Annotation records were associated with random identifiers before anonymised, aggregated outputs were prepared for release.

\subsection*{Data and Code Availability}

\textsc{DocLayout-MM-RAG Bench} (version 1.0.0) is publicly available on Zenodo at \url{https://doi.org/10.5281/zenodo.25562830}~\cite{brown2026doclayoutbench}. The package contains document and source manifests, reference layouts, paired document- and collection-scoped questions, reference answers, support identifiers and reconstruction utilities. It also includes the reported aggregate results, the prompts from Online Resource 1 and a reference implementation of the support-recovery metrics. The example configurations and run-manifest template are illustrative. The original execution manifests, raw predictions and full experimental pipelines are separate from this release.

Source PDFs, rendered page images and element-aligned OCR are excluded. The source manifests record public URLs, expected checksums and any page selection. Source availability depends on the original providers. Users can verify locally obtained PDFs, render pages at 300 dpi and regenerate OCR as a derived representation.

\subsection*{Author Contributions}

Andrew Brown: Conceptualisation, Methodology, Software, Data curation, Formal analysis, Investigation, Visualisation, Project administration, Writing -- original draft, and Writing -- review and editing.

Christopher Baker: Validation, including review of benchmark annotations.

Karen Rafferty: Supervision.

Barry Devereux: Supervision, Validation, including review and final adjudication of benchmark annotations, and Writing -- review and editing.

\bibliography{sn-bibliography}

\end{document}